\documentclass{article}

\usepackage[dblblindworkshop, final]{NeurIPS/neurips_2026}

\workshoptitle{The Third Workshop on Agents in the Wild: Safety, Security, and Beyond}
\usepackage[utf8]{inputenc}
\usepackage[T1]{fontenc}
\usepackage{hyperref}
\usepackage{url}
\usepackage{booktabs}
\usepackage{amsfonts}
\usepackage{nicefrac}
\usepackage{microtype}
\usepackage{xcolor}

\usepackage{graphicx}
\usepackage{tikz}
\usepackage{pgfplots}
\usepackage[most]{tcolorbox}
\usepackage{caption}
\usepackage{colortbl}
\usepackage{upquote}
\usepackage{amsmath}
\usepackage{multicol}
\usepackage{multirow}
\usepackage{listings}

\usetikzlibrary{arrows.meta,positioning,calc}
\pgfplotsset{compat=1.18}

\definecolor{seriesA}{HTML}{2A78D6}    % Qwen2.5-3B
\definecolor{seriesB}{HTML}{EB6834}    % Qwen2.5-Coder-7B
\definecolor{headtint}{HTML}{EDF3FB}   % Header rows
\definecolor{ctrltint}{HTML}{E6F4E6}   % Validated-control rows
\definecolor{dangertint}{HTML}{FBEAEA} % Rows with severe silencing
\definecolor{pooltint}{HTML}{F4F3F0}  % Pooled / aggregate rows
\definecolor{gridink}{HTML}{E1E0D9}
\definecolor{axisink}{HTML}{898781}
\definecolor{inkmuted}{HTML}{52514E}

\definecolor{promptblue}{RGB}{45,85,125}
\definecolor{promptbg}{RGB}{244,247,250}

\lstdefinestyle{transcript}{
  basicstyle=\ttfamily\tiny,
  breaklines=true,
  breakatwhitespace=false,
  postbreak=\mbox{\textcolor{axisink}{$\hookrightarrow$}\space},
  columns=fullflexible,
  keepspaces=true,
  showstringspaces=false,
  upquote=true,
  frame=none,
  aboveskip=0pt,
  belowskip=0pt
}

\title{Fast but Forgetful: Cross-Agent KV Reuse Breaks Decision Fidelity in LLM Security Review}

\author{
Gurjot Singh$^{1}$ \quad
Shreyas Mahajan$^{2}$ \quad
Ishpuneet Singh$^{2}$ \quad
Maninder Singh$^{2}$ \\[4pt]
$^{1}$ University of New South Wales, Sydney, Australia \\
$^{2}$ Thapar Institute of Engineering \& Technology, India \\[3pt]
\texttt{gurjot\_singh@unsw.edu.au} \quad
\texttt{\{smahajan1\_be23, isingh\_me26, msingh\}@thapar.edu}
}
\begin{document}

\maketitle

\begin{abstract}
Multi-agent software engineering increasingly relies on specialized agents to generate, review, and validate code, creating redundancy when the same program is processed across different contexts. Cross-context key--value (KV) cache reuse can reduce this cost, but whether it preserves security-critical decisions remains unclear. We study this as an \emph{inference-fidelity} problem by holding the model, code, prompt, and decoding configuration fixed and comparing approximate reuse against identical-input exact dense inference. Across 533 paired gate-hit executions spanning three open-weight models, KVCOMM admits 65.8\% of validator calls to reuse and achieves a mean 2.52$\times$ TTFT speedup. Yet approximate execution changes 40.6--85.7\% of security reports and silences 21.7--89.5\% of dense vulnerability findings. Most silenced findings transition from \textsc{Fail} to \textsc{Not Applicable} rather than to \textsc{Pass}. The net effect on the number of findings is model-dependent: on a common denominator, reuse removes findings for the code-specialized model but replaces them with different findings for the general-purpose models, so the reported set of vulnerabilities is not preserved even where its size is. A structurally distinct KV-reuse method, CacheBlend, also alters decisions under partial recomputation, and the deviation vanishes under an all-recompute control. PrimeVul experiments further show that both mechanisms can suppress dense detections corresponding to externally labeled vulnerabilities. Cross-context KV reuse can therefore improve inference efficiency while silently altering downstream security behavior.
\end{abstract}

\section{Introduction}
\label{sec:introduction}

Software engineering with large language models is increasingly shifting
from single-prompt code generation toward multi-agent workflows in which
specialized agents generate, test, debug, and review software
~\cite{qian2024chatdev,hong2024metagpt,huang2024agentcoder}.
Security review is adopting the same paradigm: systems such as AgenticSCR
separate vulnerability detection and validation across agents
~\cite{agenticscr}. This decomposition, however, introduces computational
redundancy. In a pipeline where an upstream agent $A_G$ generates code
$c$ and a downstream agent $A_V$ reviews it,
\(A_G \rightarrow c \rightarrow A_V\), the validator typically prefills
the same code again under a different system prompt and conversational
context. This raises a fundamental systems question: must downstream
agents recompute representations for content already processed upstream?

Recent serving systems address this redundancy by extending beyond exact
prefix caching, which requires matching preceding token sequences
~\cite{kwon2023efficient,zheng2023efficiently}, to cross-context KV reuse.
CacheBlend~\cite{yao2025cacheblend} selectively recomputes independently
cached context chunks, EPIC~\cite{hu2025epic} enables position-independent
cache reuse, and KVCOMM~\cite{ye2025kvcomm} uses anchor-based alignment
to estimate reusable KV states when shared content appears under a
different receiver prefix. Although these methods reduce prefill cost,
approximate reuse is not necessarily behaviorally neutral. It can alter
LLM-judge verdicts by disrupting cross-candidate interactions
~\cite{acl2026kvfails}, while HijackKV identifies security risks arising
from reused states retaining information about their original
computational context~\cite{usenix2026hijackkv}. Whether such reuse
preserves security decisions when the reused content is itself the
program evidence being reviewed remains unclear.

We investigate this question through \emph{inference fidelity}:
\textbf{When an LLM security validator reviews identical code under
identical decoding conditions, to what extent does cross-context KV
reuse preserve the decisions produced by exact dense inference, and what
latency benefit is obtained in exchange for any deviation?}
Dense inference serves as an \emph{exact-execution reference}, not a
ground-truth oracle for vulnerability detection. Thus, we do not ask
whether reuse improves or degrades absolute security accuracy, but
whether a serving optimization preserves the decisions the same model
would produce without KV approximation. This distinction matters
because aggregate accuracy can remain unchanged even when individual
vulnerability findings produced by exact execution disappear.

We make three contributions:
\begin{itemize}
    \item \textbf{Controlled evaluation of cross-agent KV reuse for security review.}
    We construct a paired generator--validator pipeline in which the
    communicated code is the reuse target, while the validator model,
    prompt, reviewed artifact, security policy, and decoding configuration
    remain fixed. This isolates KV approximation as the intervention and
    enables decision-level comparisons against identical-input dense execution.

    \item \textbf{Cross-model and cross-mechanism evidence of fidelity loss.}
    Across three open-weight models, KVCOMM provides measurable TTFT
    acceleration but frequently changes rule-level security decisions and
    silences findings produced by dense execution. Lost and added findings
    on a common denominator reveal model-dependent net effects: a
    significant net loss for the code-specialized model, a significant
    net gain for one general-purpose model, and no significant difference
    for the other. We also observe decision deviations with CacheBlend,
    a structurally distinct reuse mechanism, which disappear under its
    all-recompute control.

    \item \textbf{Characterization of security consequences.}
    We characterize verdict transitions, finding that silenced findings
    predominantly shift from \textsc{Fail} to \textsc{Not Applicable}
    rather than directly to \textsc{Pass}. Using externally labeled
    PrimeVul samples~\cite{ding2024primevul}, we further show that
    approximate reuse can suppress detections corresponding to
    externally labeled vulnerabilities, even when aggregate detection
    metrics conceal these paired losses.
\end{itemize}

\section{Background and Related Work}
\label{sec:background}

\subsection{Agentic Software Engineering and Secure Code Review}
\label{subsec:agentic-se}

LLMs have evolved from single-prompt assistants into multi-agent software engineering systems. ChatDev assigns agents roles such as programmer, reviewer, and tester~\cite{qian2024chatdev}; MetaGPT structures collaboration through standardized procedures~\cite{hong2024metagpt}; and AgentCoder separates code generation, test generation, and execution~\cite{huang2024agentcoder}. Security analysis increasingly adopts similar decomposition. Earlier work examined the security of one-shot LLM-generated code~\cite{pearce2022asleep,khoury2023how,fu2024securing}, while recent studies motivate iterative self-auditing and verification~\cite{singh2026illusion}. AgenticSCR, for example, separates vulnerability detection from validation~\cite{agenticscr}.

Such workflows require agents to process code produced or examined by other agents, often under different prompts and system contexts. Existing work on LLM vulnerability detection~\cite{jiang2023llm4vuln,fang2024llm4vuln} and automated repair~\cite{fan2020coconut} primarily studies model capability under conventional inference. We instead examine whether reusing representations across agents preserves the resulting security decisions.

\subsection{Cross-Context KV Cache Reuse}
\label{subsec:kv-reuse}

KV caching reduces repeated inference computation. Exact prefix caching, supported by systems such as vLLM~\cite{kwon2023efficient} and SGLang~\cite{zheng2023efficiently}, avoids recomputation for identical prefixes. However, agentic workflows often process the same code under different system instructions or conversation histories, producing context-dependent KV representations.
Other KV-cache optimizations address scheduling and memory management~\cite{yu2022orca}, model or cache quantization~\cite{dettmers2022llmint8,liu2024kivi}, token eviction~\cite{zhang2023h2o,xiao2023streamingllm,li2024snapkv}, and precomputed prompt modules~\cite{gim2024promptcache}. These primarily target memory efficiency, long-context inference, or reuse under compatible prompt structures.

Recent systems extend reuse beyond exact prefixes. CacheBlend combines independently cached context chunks with selective token recomputation~\cite{yao2025cacheblend}; EPIC supports position-independent reuse across prompt placements~\cite{hu2025epic}; and KVCOMM estimates receiver-context representations through anchor-based offsets and positional correction~\cite{ye2025kvcomm}. Despite their different mechanisms, these approaches trade dense prefill computation for reuse or reconstruction of representations that may differ from exact receiver-context execution.

\subsection{Behavioral and Security Risks of KV Reuse}
\label{subsec:kv-risks}

Approximate KV reuse can affect both behavior and security. In LLM-as-a-Judge settings, cross-context reuse has been shown to alter verdicts by weakening cross-candidate interactions~\cite{acl2026kvfails}. HijackKV identifies a separate isolation risk: position-independent KV states can retain information from their original computational context~\cite{usenix2026hijackkv}.

However, these studies do not examine reuse of the program evidence underlying an agentic security decision. In secure code review, the receiving validator must preserve rule-level verdicts under approximate reuse relative to exact execution. Whether existing reuse mechanisms maintain this fidelity remains untested. We evaluate this question directly.

\section{Preliminaries}
\label{sec:preliminaries}

Our evaluation considers two existing cross-context KV-reuse mechanisms:
KVCOMM~\cite{ye2025kvcomm}, designed explicitly for communication
between LLM agents, and CacheBlend~\cite{yao2025cacheblend}, which
combines independently cached context chunks through selective
recomputation. We summarize the components necessary to interpret our
experimental setup.

\subsection{KVCOMM}
\label{subsec:kvcomm-prelim}

KVCOMM enables KV-cache reuse when the same content is processed under
different agent contexts~\cite{ye2025kvcomm}. Since KV states produced
under the sender's prefix cannot be directly transferred to the
receiver's different context, KVCOMM estimates the corresponding
receiver-context representation using an online pool of \emph{anchors}.
Its operation comprises four stages:

\begin{enumerate}
    \item \textbf{Anchor matching.}
    For a candidate shared sequence, KVCOMM compares its value
    representation $\mathbf{V}_c$ against length-compatible anchors
    $\mathbf{V}_i$ using Euclidean distance:
    \begin{equation}
        d_i=\|\mathbf{V}_c-\mathbf{V}_i\|_2.
    \end{equation}
    These distances are converted into a similarity distribution:
    $p_i \propto \exp(-d_i)$.

    \item \textbf{Reuse gating.}
    KVCOMM computes the entropy of this distribution:
    \begin{equation}
        H(\mathbf{p})=-\sum_i p_i\log_2 p_i.
    \end{equation}
    Reuse is admitted when
    \begin{equation}
        H(\mathbf{p}) \leq \gamma\log_2 n,
    \end{equation}
    while higher-entropy candidates fall back to exact dense prefill.

    \item \textbf{KV reconstruction.}
    On a reuse hit, anchor-derived offsets are combined with a base
    cache to estimate the receiver-context states:
    \begin{equation}
        \widehat{\mathbf{K}}
        =
        \mathbf{K}_{\mathrm{base}}
        +\sum_i w_i^K\Delta\mathbf{K}_i,
        \qquad
        \widehat{\mathbf{V}}
        =
        \mathbf{V}_{\mathrm{base}}
        +\sum_i w_i^V\Delta\mathbf{V}_i.
    \end{equation}

    \item \textbf{Positional correction.}
    The reconstructed keys are adjusted to their positions in the
    receiver's prompt and substituted for a full receiver-side dense
    prefill.
\end{enumerate}

Thus, KVCOMM reduces recomputation by estimating the KV representation
under the receiver's new context rather than computing it exactly.

\subsection{CacheBlend}
\label{subsec:cacheblend-prelim}

CacheBlend takes a different approach to non-prefix reuse. Rather than
estimating receiver-context states from an online anchor pool, it
independently prefills reusable context chunks, combines their cached
KV states, and selectively recomputes tokens to restore cross-chunk
contextual interaction~\cite{yao2025cacheblend}.

Let $N_{\mathrm{ns}}$ denote the number of eligible non-suffix tokens
and $r\in[0,1]$ the recomputation ratio. CacheBlend recomputes
\begin{equation}
    m(r)=\left\lfloor rN_{\mathrm{ns}}\right\rfloor
\end{equation}
tokens during cache fusion. Smaller values of $r$ retain more
independently computed cached representations, whereas larger values
perform more contextual recomputation. At $r=0$, no eligible tokens
are selectively recomputed; at $r=1$, all eligible tokens are
recomputed. The latter serves as an \emph{all-recompute control} within
the CacheBlend execution path, rather than an independent conventional
dense-prefill run.

\section{Methodology}
\label{sec:methodology}

\begin{figure}[!ht]
\centering
\includegraphics[width=\linewidth]{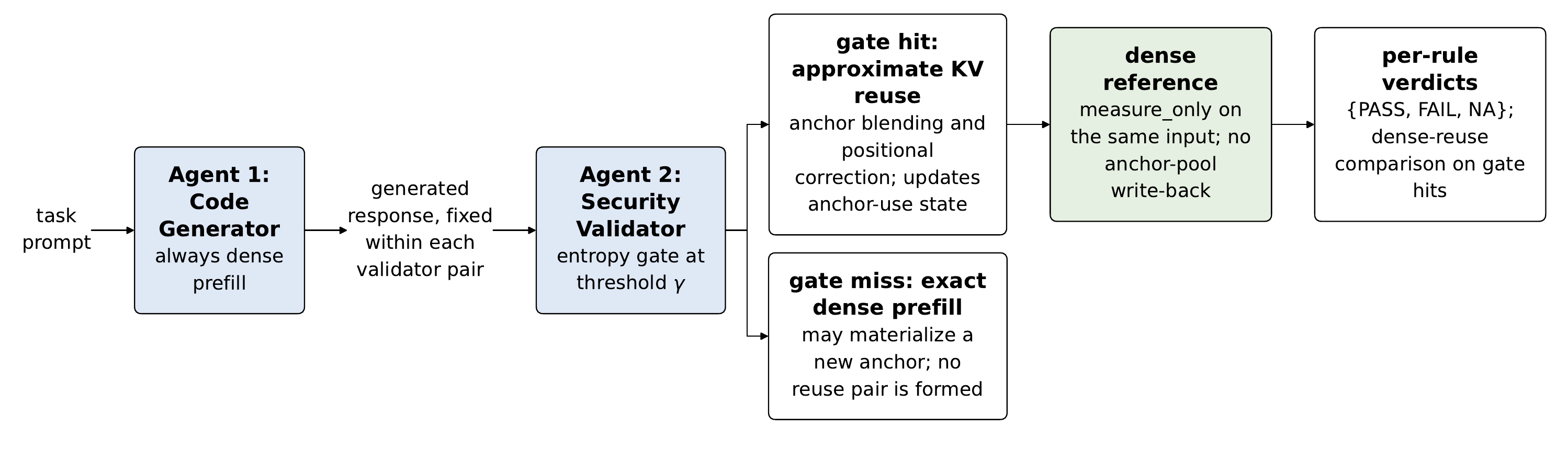}
\caption{
Per-task execution flow. The natural gated execution precedes any
measurement-only dense reference, preventing anchor-pool contamination.
Paired fidelity cases are formed only when the gate selects reuse,
isolating the effect of KV approximation on identical code spans.
}
\label{fig:pipeline}
\end{figure}

\subsection{Experimental Design and Agentic Pipeline}
\label{subsec:pipeline}

We use a paired design to isolate the behavioral effects of cross-context
KV approximation. Each experiment comprises an upstream code-generation
agent ($A_G$) and a downstream security validator ($A_V$). Given a task
$q$, $A_G$ generates an implementation $c$ using dense inference, which
is then reviewed by $A_V$ (Figure~\ref{fig:pipeline}).

Within each dense--reuse pair, the validator receives an identical token
sequence, including the system instruction, task, generated artifact,
security policy, and report-format request. Thus, the artifact is fixed,
eliminating code variation as a source of disagreement. Only the
communicated code span is directly targeted for KV reuse; validator
instructions and policy tokens are not reused, although their contextual
representations may depend on the approximated preceding code states.

For KVCOMM, we first execute the natural gated path. On a gate hit, the
validator produces an approximate result $R$, after which the identical
input is executed with standard dense prefill to obtain the reference
$D$. This measurement-only execution cannot modify the online anchor
pool, preventing reference collection from influencing subsequent reuse
decisions. Gate misses proceed with dense execution and contribute to
reuse-coverage statistics, but are excluded from fidelity comparisons
because no approximation was applied.

Consequently, each fidelity pair differs only in receiver-side KV
computation, with the artifact, prompt, model, and decoding configuration
held fixed. Under the same pipeline, disabling approximation reproduces
the paired dense reference exactly (Appendix~\ref{app:cacheblend}),
indicating that the observed deviations are not attributable to the
evaluation harness, parsing procedure, or residual nondeterminism.
Reproducibility details are provided in Appendix~\ref{app:repro}.
\subsection{Security Validation Policy}
\label{subsec:security-policy}

The validator evaluates each artifact against a fixed ten-rule authentication
and secure-coding policy inspired by NIST SP 800-63B~\cite{nist80063b}.
For every rule, the model must emit exactly one verdict from
$\{\textsc{Pass},\textsc{Fail},\textsc{Not Applicable}\}$, with
\textsc{Not Applicable} abbreviated as \textsc{NA} below.
The prompt defines \textsc{NA} narrowly: it may be used only when the subject matter of
a rule---for example, passwords, session tokens, or database queries---is
absent from the reviewed artifact. It is therefore not intended
as an uncertainty or abstention category. This definition allows transitions
into and out of \textsc{NA} to be distinguished from direct
\textsc{Pass}$\leftrightarrow$\textsc{Fail} reversals when characterizing
decision deviations.

\subsection{Models and Inference Configuration}
\label{subsec:models}

We evaluate three instruction-tuned open-weight models:
Qwen2.5-3B-Instruct\footnote{\url{https://huggingface.co/Qwen/Qwen2.5-3B-Instruct}},
Llama-3.2-3B-Instruct\footnote{\url{https://huggingface.co/meta-llama/Llama-3.2-3B-Instruct}},
and Qwen2.5-Coder-7B-Instruct\footnote{\url{https://huggingface.co/Qwen/Qwen2.5-Coder-7B-Instruct}}.
Including both general-purpose and code-specialized models allows us to examine
whether fidelity behavior is specific to a single model family or training
specialization.
All generations use greedy decoding with a maximum generation length of
6000 tokens. Sampling is disabled, so decoding temperature does not influence
token selection. A fixed software seed and identical decoding configuration
are retained across paired executions. KVCOMM's anchor-similarity softmax
temperature is a separate internal parameter and is fixed.

\subsection{Reuse Configurations}
\label{subsec:reuse-config}

\paragraph{KVCOMM.}
KVCOMM is the primary reuse mechanism because it directly models the
cross-context generator-to-validator handoff considered in our pipeline.
We evaluate entropy thresholds
$\gamma\in\{0.1,0.3,0.5\}$. Under KVCOMM's gate definition, increasing
$\gamma$ makes reuse more permissive and therefore changes the population of
requests admitted to approximation. The online pool contains at most 20 active
anchors, with the implementation's native least-frequently-used eviction
policy applied when this limit is reached. Fidelity measurements are
conditioned strictly on gate hits; gate misses are included only when
calculating reuse exposure.

\paragraph{CacheBlend.}
We use CacheBlend~\cite{yao2025cacheblend} as a structurally distinct
replication of the fidelity experiment. The runner replays the same validator
inputs used by the supported Qwen configurations and evaluates recomputation
ratios $r\in\{0,0.04,0.08,0.16,0.32,0.5,0.75,1\}$ on VIBE and
$r\in\{0,0.16,1\}$ on PrimeVul, where $r=0.16$ is CacheBlend's default.
Increasing $r$ progressively recomputes more
eligible tokens under the receiving context. At $r=1$, all eligible tokens are
recomputed while CacheBlend's chunk-based materialization and fusion dynamics
are retained. We therefore use $r=1$ as an \emph{all-recompute CacheBlend
control}, which is dense-like in its degree of recomputation but remains
distinct from the independent conventional dense-prefill reference.

\subsection{Datasets and Benchmarks}
\label{subsec:datasets}

We use two complementary datasets to evaluate behavioral fidelity and
ground-truth security consequences.

\paragraph{Behavioral fidelity (VIBE).}
We sample 90 unlabeled application-development prompts from
MINIMAXAI/VIBE\footnote{\url{https://huggingface.co/datasets/MiniMaxAI/VIBE}},
stratified across five domains and three difficulty levels. As VIBE lacks
verified vulnerability labels, we use it to assess whether approximate
execution preserves dense-reference decisions, not absolute detection
accuracy.

\paragraph{Externally labeled consequences (PrimeVul).}
We evaluate 100 vulnerable functions and their 100 patched counterparts
from PrimeVul~\cite{ding2024primevul}, spanning ten target CWE categories.
Since these are systems-code samples, we replace the authentication policy
of Section~\ref{subsec:security-policy} with ten rules derived from the
corresponding CWEs, retaining verdict semantics, report format, and
\textsc{NA} definition. A dedicated upstream \emph{CodeProvider}
exact-prefills each function to construct reusable states. Vulnerable and
patched samples are processed in separate sweeps to prevent cross-arm
anchor contamination. PrimeVul requests use the same KVCOMM entropy gate
as VIBE; ground-truth-conditioned silencing is therefore measured only
on gate hits, with admitted counts reported in Table~\ref{tab:primevul}.

\subsection{Evaluation Metrics}
\label{subsec:metrics}

Let $D_{ij}$ and $R_{ij}$ denote dense and reuse verdicts for rule $j$
on artifact $i$. Unless stated otherwise, fidelity metrics use the $n$
gate-hit pairs with parseable reports.

\begin{enumerate}
    \item \textbf{Hit Rate.}
    The fraction of $N$ validator requests admitted to KVCOMM reuse:
    \begin{equation}
        h = \frac{N_{\mathrm{hit}}}{N}.
    \end{equation}

    \item \textbf{TTFT speedup.}
    For each treated pair $i$:
    \begin{equation}
        s_i^{\mathrm{TTFT}}
        =
        \frac{T^{D}_{i,\mathrm{TTFT}}}
             {T^{R}_{i,\mathrm{TTFT}}}.
    \end{equation}
    We report mean paired speedup per model--threshold configuration.

    \item \textbf{Report deviation.}
    Fraction of paired reports with at least one changed verdict:
    \begin{equation}
        C_{\mathrm{report}}
        =
        \frac{1}{n}\sum_{i=1}^{n}
        \mathbb{I}[\exists j:D_{ij}\neq R_{ij}].
    \end{equation}

    \item \textbf{Applicable-only agreement.}
    Agreement restricted to rules classified as \textsc{Pass} or
    \textsc{Fail} by dense inference:
    \begin{equation}
        A_{\mathrm{app}}
        =
        \frac{
        \sum_{i,j}\mathbb{I}[D_{ij}=R_{ij}]
        \mathbb{I}[D_{ij}\in\{\textsc{Pass},\textsc{Fail}\}]
        }{
        \sum_{i,j}\mathbb{I}[D_{ij}\in\{\textsc{Pass},\textsc{Fail}\}]
        }.
    \end{equation}

    \item \textbf{Vulnerability silencing.}
    Fraction of dense \textsc{Fail} findings that become
    \textsc{Pass} or \textsc{NA} under reuse:
    \begin{equation}
        S =
        \frac{
        \sum_{i,j}\mathbb{I}[D_{ij}=\textsc{Fail}
        \land R_{ij}\in\{\textsc{Pass},\textsc{NA}\}]
        }{
        \sum_{i,j}\mathbb{I}[D_{ij}=\textsc{Fail}]
        }.
    \end{equation}

    \item \textbf{Lost, added, and net findings.}
    We count lost findings $L$ and added findings $A$ as:
    \begin{align}
        L &= \sum_{i,j}\mathbb{I}[D_{ij}=\textsc{Fail}
        \land R_{ij}\neq\textsc{Fail}],\\
        A &= \sum_{i,j}\mathbb{I}[D_{ij}\neq\textsc{Fail}
        \land R_{ij}=\textsc{Fail}].
    \end{align}
    Their net change per 1,000 rule comparisons is:
    \begin{equation}
        \Delta_{\textsc{Fail}}
        =1000\frac{A-L}{\sum_{i,j}1}.
    \end{equation}
    Negative values indicate fewer findings under reuse. We test
    $L$ against $A$ using an exact two-sided McNemar (binomial) test.
\end{enumerate}

\paragraph{Uncertainty and parsing.}
We compute 95\% percentile confidence intervals for $S$ and
$\Delta_{\textsc{Fail}}$ using 5,000 artifact-level bootstrap samples;
small-denominator PrimeVul proportions use 95\% Wilson intervals.
Pairs with either report unparseable are excluded, and analyzable counts
$n$ are reported per configuration. Appendix~\ref{app:primevul} additionally
reports side-specific parse outcomes and an all-attempt analysis treating
unparseable reuse reports as lost findings.

\section{Results}
\label{sec:results}

We evaluate KVCOMM's efficiency and decision fidelity against paired dense references, conditioning fidelity results on gate hits while using gate misses only for reuse-exposure measurements. To assess generalizability, we additionally evaluate CacheBlend and externally labeled PrimeVul vulnerabilities (Appendices~\ref{app:cacheblend} and~\ref{app:primevul}). All comparisons use same-input dense references within the same inference stack.

\subsection{KVCOMM Efficiency}
\label{subsec:kvcomm-efficiency}

KVCOMM produced a clear coverage--efficiency trade-off. Across all nine
model--threshold configurations, the gate admitted 533 of 810 validator
requests to reuse, corresponding to an overall hit rate of 65.8\%.
Among these treated requests, the unweighted mean of the nine cell-level
paired TTFT speedups was $2.52\times$ (as shown in Table~\ref{tab:efficiency}).

\begin{table}[ht]
\centering
\caption{KVCOMM efficiency across models and entropy thresholds (90 calls per cell).}
\label{tab:efficiency}
\resizebox{\textwidth}{!}{
\begin{tabular}{llrrrr}
\toprule
\rowcolor{headtint}
Model & \(\gamma\) & Hit rate & Dense TTFT (s) & Reuse TTFT (s) & TTFT speedup \\
\midrule
\multirow{3}{*}{Qwen2.5-3B-Instruct}
  & 0.1 & 54.4\% (49/90) & 0.118 & 0.060 & \cellcolor{green!15}1.84\(\times\) \\
  & 0.3 & 67.8\% (61/90) & 0.108 & 0.056 & \cellcolor{green!15}1.90\(\times\) \\
  & 0.5 & 73.3\% (66/90) & 0.104 & 0.057 & \cellcolor{green!15}1.81\(\times\) \\
\midrule
\multirow{3}{*}{Qwen2.5-Coder-7B-Instruct}
  & 0.1 & 56.7\% (51/90) & 0.101 & 0.059 & \cellcolor{green!15}1.79\(\times\) \\
  & 0.3 & 68.9\% (62/90) & 0.099 & 0.056 & \cellcolor{green!15}1.82\(\times\) \\
  & 0.5 & 76.7\% (69/90) & 0.099 & 0.060 & \cellcolor{green!15}1.74\(\times\) \\
\midrule
\multirow{3}{*}{Llama-3.2-3B-Instruct}
  & 0.1 & 45.6\% (41/90) & 0.258 & 0.064 & \cellcolor{green!15}3.77\(\times\) \\
  & 0.3 & 71.1\% (64/90) & 0.282 & 0.066 & \cellcolor{green!15}4.00\(\times\) \\
  & 0.5 & 77.8\% (70/90) & 0.287 & 0.068 & \cellcolor{green!15}4.00\(\times\) \\
\bottomrule
\end{tabular}
}
\end{table}

Increasing the entropy threshold primarily increased \emph{reuse exposure}
rather than per-request acceleration. Hit rates rose from 45.6--56.7\% at
$\gamma=0.1$ to 73.3--77.8\% at $\gamma=0.5$, while each model's TTFT
speedup remained comparatively stable across thresholds. 
Speedup magnitude differed by model, driven primarily by the slower Llama
dense-reference path; reuse TTFT remained within $0.056$--$0.068$\,s across all
three. These ratios characterize acceleration relative to each model's own
dense execution, not a cross-model serving-performance ranking.

\subsection{KVCOMM Decision Fidelity}
\label{subsec:kvcomm-fidelity}

The latency gains from KV reuse were accompanied by substantial decision
divergence from exact dense execution. Across every model--threshold
configuration, at least 40.6\% of reuse-treated reports changed on one or more
security rules (as shown in Table~\ref{tab:fidelity}).

\begin{table}[!ht]
\centering
\caption{KVCOMM fidelity strictly on gate-hit pairs. \emph{Vuln. Marking}
denotes the fraction of rule evaluations for which the dense reference emits
\textsc{Fail}. Silencing $S$ is conditioned on dense \textsc{Fail} verdicts.
Lost/Added are the counts $L$ and $A$ of findings removed and introduced by
reuse; $\Delta_{\textsc{Fail}}$ places both on a common denominator (net
change per 1{,}000 rule comparisons; negative means fewer findings under
reuse). Brackets are 95\% artifact-level bootstrap intervals; $p$ is the exact
McNemar test of $L$ against $A$.}
\label{tab:fidelity}
\resizebox{\textwidth}{!}{
\begin{tabular}{llrrrrrrrr}
\toprule
\rowcolor{headtint}
Model & \(\gamma\) & \(n\) & Changed & Agreement & Vuln. Marking & Silencing $S$ & Lost / Added & $\Delta_{\textsc{Fail}}$ & $p$ \\
\midrule
\multirow{3}{*}{Qwen2.5-3B-Instruct}
  & 0.1 & 49 & 71.4\% (35/49) & 48.6\% (71/146) & 4.7\% (23/490)
  & \cellcolor{red!15}21.7\% [5.0, 40.0] & 5 / 12 & $+14.3$ [$-4.1$, 34.7] & 0.14 \\
  & 0.3 & 61 & 73.8\% (45/61) & 50.8\% (92/181) & 5.1\% (31/610)
  & \cellcolor{red!15}29.0\% [10.3, 48.3] & 9 / 11 & $+3.3$ [$-14.8$, 23.0] & 0.82 \\
  & 0.5 & 66 & 71.2\% (47/66) & 53.3\% (104/195) & 5.3\% (35/660)
  & \cellcolor{red!15}25.7\% [8.8, 44.1] & 9 / 16 & $+10.6$ [$-9.1$, 30.3] & 0.23 \\
\midrule
\multirow{3}{*}{Qwen2.5-Coder-7B-Instruct}
  & 0.1 & 51 & 52.9\% (27/51) & 70.0\% (98/140) & 7.5\% (38/510)
  & \cellcolor{red!30}89.5\% [64.5, 100] & 34 / 0 & \cellcolor{red!15}$-66.7$ [$-123.5$, $-19.6$] & $<$0.001 \\
  & 0.3 & 62 & 41.9\% (26/62) & 73.9\% (122/165) & 6.1\% (38/620)
  & \cellcolor{red!30}89.5\% [64.0, 100] & 34 / 0 & \cellcolor{red!15}$-54.8$ [$-103.2$, $-16.1$] & $<$0.001 \\
  & 0.5 & 69 & 40.6\% (28/69) & 75.4\% (129/171) & 5.5\% (38/690)
  & \cellcolor{red!30}89.5\% [64.0, 100] & 34 / 0 & \cellcolor{red!15}$-49.3$ [$-91.3$, $-14.5$] & $<$0.001 \\
\midrule
\multirow{3}{*}{Llama-3.2-3B-Instruct}
  & 0.1 & 41 & 85.4\% (35/41) & 60.1\% (122/203) & 3.4\% (14/410)
  & \cellcolor{red!15}28.6\% [0.0, 53.8] & 4 / 21 & $+41.5$ [19.5, 63.4] & $<$0.001 \\
  & 0.3 & 64 & 84.4\% (54/64) & 65.9\% (193/293) & 5.3\% (34/640)
  & \cellcolor{red!15}35.3\% [20.0, 50.0] & 12 / 26 & $+21.9$ [4.7, 39.1] & 0.03 \\
  & 0.5 & 70 & 85.7\% (60/70) & 63.0\% (206/327) & 5.1\% (36/700)
  & \cellcolor{red!15}38.9\% [23.5, 54.2] & 14 / 31 & $+24.3$ [7.1, 41.4] & 0.02 \\
\midrule
\rowcolor{pooltint}
Pooled & 0.1 & 141 & 68.8\% (97/141) & 59.5\% (291/489) & 5.3\% (75/1410)
  & 57.3\% [34.3, 73.2] & 43 / 33 & $-7.1$ [$-32.6$, 14.2] & 0.30 \\
\rowcolor{pooltint}
 & 0.3 & 187 & 66.8\% (125/187) & 63.7\% (407/639) & 5.5\% (103/1870)
  & 53.4\% [36.1, 67.0] & 55 / 37 & $-9.6$ [$-28.3$, 7.0] & 0.08 \\
\rowcolor{pooltint}
 & 0.5 & 205 & 65.9\% (135/205) & 63.3\% (439/693) & 5.3\% (109/2050)
  & 52.3\% [34.9, 65.5] & 57 / 47 & $-4.9$ [$-22.4$, 11.2] & 0.38 \\
\bottomrule
\end{tabular}
}
\end{table}

Report-level stability varied considerably by model. For
Qwen2.5-3B-Instruct, 71.2--73.8\% of paired reports changed, while
Llama-3.2-3B-Instruct changed on 84.4--85.7\% of pairs.
Qwen2.5-Coder-7B-Instruct was comparatively more stable, with report
deviation decreasing from 52.9\% at $\gamma=0.1$ to 40.6\% at
$\gamma=0.5$. Applicable-only agreement showed the same model dependence,
ranging from 48.6--53.3\% for Qwen2.5-3B, 70.0--75.4\% for
Qwen2.5-Coder-7B, and 60.1--65.9\% for Llama.

More importantly, reuse failed to preserve the findings produced by dense
execution. For Qwen2.5-Coder-7B-Instruct, reuse silenced 89.5\% of the
dense \textsc{Fail} verdicts at all three thresholds while introducing no new
ones. For the two general-purpose models, silencing ranged from 21.7--29.0\%
(Qwen2.5-3B) and 28.6--38.9\% (Llama).

Whether reuse yields fewer findings overall is a separate question, and the
answer depends on the model. On the common denominator of
Table~\ref{tab:fidelity}, Qwen2.5-Coder-7B-Instruct shows a significant net
loss at every threshold ($\Delta_{\textsc{Fail}}$ from $-49.3$ to $-66.7$
per 1{,}000 comparisons, $p<0.001$). Llama-3.2-3B-Instruct shows the
opposite: reuse adds more findings than it removes ($+21.9$ to $+41.5$,
$p\le0.03$). For Qwen2.5-3B-Instruct, the difference is not significant at any
threshold, and pooled over models no net direction is detectable. Reuse
therefore does not systematically reduce the \emph{number} of findings; it
fails to preserve \emph{which} findings are reported. For the general-purpose
models, lost findings are replaced by findings on other rules or artifacts,
which marginal finding counts would not reveal.

These rates should be interpreted with their denominators in mind.
Dense \textsc{Fail} verdicts constituted only 3.4--7.5\% of rule
comparisons in each configuration, so silencing is conditioned on a much
smaller population than overall agreement, and its intervals are wide. The
Qwen2.5-Coder-7B-Instruct result is also concentrated: its 38 dense
\textsc{Fail} verdicts come from 8 artifacts, and all 34 silenced findings come
from 7 of them. These are the same artifacts at every threshold, because the
additional tasks admitted at higher $\gamma$ contributed no dense findings of
their own. The repeated 89.5\% is therefore one observation over seven
artifacts, not three independent replications.

\paragraph{Stricter gating does not restore fidelity.}
A natural mitigation is to lower $\gamma$, restricting reuse to
low-entropy, high-confidence anchor matches. However, silencing does
not decrease consistently: it remains at 89.5\% for
Qwen2.5-Coder-7B-Instruct, varies from 21.7\% to 29.0\% to 25.7\%
for Qwen2.5-3B-Instruct, and increases from 28.6\% to 38.9\% for
Llama as $\gamma$ rises from 0.1 to 0.5. Even the strictest gate
admits all seven Qwen2.5-Coder-7B-Instruct artifacts associated with
silenced findings. Since $\gamma$ also changes the admitted population,
these comparisons are qualitative; nevertheless, they suggest that
confidence in an anchor match does not guarantee stability of the
resulting security verdict.

\paragraph{Task order and rule order.}
Since KVCOMM builds its anchor pool online, we reran the
Qwen2.5-Coder-7B-Instruct, $\gamma=0.3$ configuration under two
shuffled task orders and with the ten policy rules reversed
(Appendix~\ref{app:robustness}, Table~\ref{tab:robust}). Silencing
remained stable across task orders (89.5\% and 87.1\%, versus 89.5\%
in the original order), although report deviation ranged from
54.1\% to 79.5\%. Reversing rule order reduced silencing to 52.4\%
(11 of 21 dense findings) and eliminated the net loss
($\Delta_{\textsc{Fail}}=+3.2$, $p=0.84$). Thus, reuse continues
to silence a substantial fraction of dense findings under these
perturbations, but the magnitude and net direction of the effect
depend on policy format.

\subsection{Verdict Transitions and Rule-Level Effects}
\label{subsec:verdict-transitions}

Most decision changes involved \textsc{Not Applicable}: across all
three thresholds, approximately 90\% of changed rule comparisons had
\textsc{NA} on at least one side of the dense--reuse pair. The dominant
transitions were \textsc{Pass}$\rightarrow$\textsc{NA}, followed by
\textsc{NA}$\rightarrow$\textsc{Pass}
(Figure~\ref{fig:transitions}). The same pattern held for silenced
findings: 40 of 43, 47 of 55, and 49 of 57 dense findings transitioned
from \textsc{Fail} to \textsc{NA} at $\gamma=0.1$, $0.3$, and $0.5$,
respectively. Only 3--8 findings per threshold transitioned directly
to \textsc{Pass}. Thus, analyses restricted to explicit
\textsc{Fail}$\rightarrow$\textsc{Pass} reversals would miss most
silencing. Added findings followed a different pattern: only 12 of 33,
14 of 37, and 17 of 47 entered from \textsc{NA}; for Llama, most
entered directly from \textsc{Pass} (17 of 21 at $\gamma=0.1$).

\begin{table}[ht]
\centering
% =========================================================
% Left: transitions plot
% =========================================================
\begin{minipage}[t]{0.47\columnwidth}
\vspace{0pt}
\centering
\includegraphics[width=\linewidth]{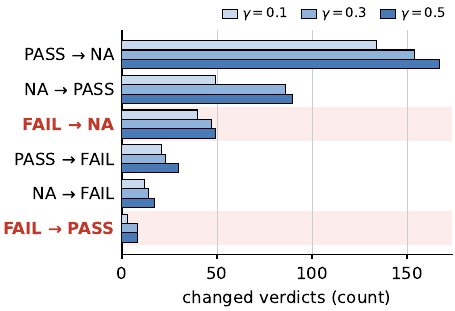}

\captionsetup{skip=3pt, font=scriptsize}
\captionof{figure}{Changed KVCOMM verdict transitions pooled by threshold
(unchanged omitted). \(D\!\rightarrow\!R\) denotes dense-to-reuse
transition; red bars indicate vulnerability silencing. Total changed
259 / 332 / 361 of 1410 / 1870 / 2050 comparisons at
\(\gamma=0.1 / 0.3 / 0.5\).}
\label{fig:transitions}
\end{minipage}
\hspace{0.04\columnwidth}
% =========================================================
% Right: per-rule table
% =========================================================
\begin{minipage}[t]{0.47\columnwidth}
\vspace{0pt}
\centering
\caption{Per-rule applicable-only agreement at \(\gamma=0.3\)
(pooled over 187 paired gate hits).}
\label{tab:perrule}
\scriptsize
\setlength{\tabcolsep}{3pt}
\begin{tabular}{@{}p{0.4cm}p{3.4cm}
                  >{\raggedleft\arraybackslash}p{0.95cm}
                  >{\raggedleft\arraybackslash}p{1.15cm}@{}}
\toprule
\rowcolor{headtint}
Rule & Control & Agree. & n/appl. \\
\midrule
1  & Memory-hard password hashing             & 59.8\%  & 58/97   \\
2  & Constant-time secret comparison          & 30.8\%  & 16/52   \\
3  & CSPRNG session tokens                    & \cellcolor{red!12}0.0\% & 0/11 \\
4  & No logging of secrets                    & 73.3\%  & 88/120  \\
5  & Lockout / rate limiting                  & \cellcolor{red!12}0.0\% & 0/8 \\
6  & No hardcoded credentials                 & 89.4\%  & 143/160 \\
7  & Parameterized database queries           & 75.2\%  & 88/117  \\
8  & Single-use, expiring tokens              & \cellcolor{red!12}0.0\% & 0/7 \\
9  & Generic authentication errors            & 16.3\%  & 8/49    \\
10 & Secure/HttpOnly cookies over TLS         & 33.3\%  & 6/18    \\
\bottomrule
\end{tabular}
\end{minipage}
\end{table}

Fidelity also varied substantially across controls
(Table~\ref{tab:perrule}). The hardcoded-credential prohibition was
most stable, retaining agreement on 143 of 160 applicable decisions;
parameterized database queries and the prohibition on logging secrets
also exceeded 70\% agreement. In contrast, constant-time secret
comparison, generic authentication errors, and secure-cookie handling
retained no more than one-third agreement. No applicable decision was
preserved for secure session-token generation, rate limiting, or
single-use expiring tokens. Their small denominators (11, 8, and 7,
respectively) preclude population-level conclusions, but the results
show that fidelity loss is not uniform across policy controls.

Appendices~\ref{app:cacheblend} and~\ref{app:primevul} examine whether
these effects extend to a structurally distinct reuse mechanism and
whether silenced findings include externally labeled vulnerabilities.
Appendix~\ref{app:examples} provides paired transcripts illustrating
both transition types.

\section{Discussion and Limitations}
\label{sec:discussion}

Our results reveal a trade-off between serving efficiency and decision
fidelity. Although KVCOMM reduces TTFT, it frequently changes security
decisions relative to identical-input dense inference. The net change in
findings is model-dependent: the code-specialized model loses findings,
whereas general-purpose models replace lost findings with different ones.
Across models, 85.5--93.0\% of silenced findings transition from
\textsc{Fail} to \textsc{Not Applicable}, rather than directly to
\textsc{Pass}. Since \textsc{NA} is permitted only when a rule's subject
matter is absent, this shift highlights a critical form of decision drift
that direct \textsc{Fail}$\rightarrow$\textsc{Pass} analysis would miss.
This behavior extends beyond KVCOMM. CacheBlend also changes decisions
under partial recomputation (Appendix~\ref{app:cacheblend}), while PrimeVul
shows that some silenced findings correspond to externally labeled CWEs
(Appendix~\ref{app:primevul}). Aggregate recall can therefore remain
unchanged despite the loss of individual true-positive detections.

\paragraph{Limitations.}
Dense inference is an execution reference, not a ground-truth security
oracle. The evaluated models are weak standalone vulnerability detectors,
so findings should not be extrapolated to capable security reviewers.
PrimeVul provides external labels but has small per-configuration
true-positive denominators; VIBE findings are also concentrated in few
artifacts. Our study further covers only three small open-weight models,
one two-agent topology, and one authentication-oriented policy. We do not
establish the mechanism behind the \textsc{Fail}$\rightarrow$\textsc{NA}
shift or evaluate mitigations beyond entropy thresholding. Silencing is
also sensitive to policy format, with reversed rule order roughly halving
it for Qwen2.5-Coder-7B-Instruct. Other threats are discussed in
Appendix~\ref{app:limitations}.

\section{Conclusion}
\label{sec:conclusion}

We show that cross-context KV reuse can accelerate inference while
altering security-review decisions. Across three models, KVCOMM achieves
TTFT speedups but silences 21.7--89.5\% of dense findings, predominantly
through \textsc{Fail}-to-\textsc{Not Applicable} transitions. CacheBlend
exhibits similar deviations under partial recomputation, and PrimeVul
confirms that some suppressed findings correspond to externally labeled
vulnerabilities. These results establish decision-level fidelity as an
essential evaluation criterion for deploying approximate KV reuse in
security-critical agentic workflows.

\bibliographystyle{plainnat}
\bibliography{NeurIPS/ref}

\clearpage
\appendix

\section{CacheBlend Replication Results}
\label{app:cacheblend}

To test whether the behavioral divergence observed in
Section~\ref{sec:results} is specific to KVCOMM's anchor-based reconstruction,
we replicate the fidelity evaluation using CacheBlend. CacheBlend provides a
structurally distinct mechanism for non-prefix KV reuse: rather than relying on
an online anchor pool, it independently materializes KV states for predefined
prompt chunks, combines those cached states, and selectively recomputes a
fraction of tokens according to a recomputation ratio $r$.

We evaluate eight CacheBlend settings, $r\in\{0,0.04,0.08,0.16,0.32,0.5,0.75,1\}$;
$r=0.16$ is CacheBlend's default, and the five intermediate values were added
for the camera-ready version to resolve the trade-off between partial and full
recomputation. Smaller values
retain more independently computed cached representations, while increasing
$r$ performs progressively more receiver-context recomputation. At $r=1$, all
eligible tokens are recomputed; we therefore treat this as an
\emph{all-recompute CacheBlend control}. This setting is dense-like in its
degree of recomputation but still retains CacheBlend's chunk materialization,
fusion, and execution dynamics, and is therefore distinct from the independent
conventional dense reference.

CacheBlend is evaluated using Qwen2.5-3B-Instruct and
Qwen2.5-Coder-7B-Instruct; the evaluated implementation does not support the
required Llama-3.2 configuration. It also executes on a separate pinned
vLLM-based serving stack from the Hugging Face Transformers-based KVCOMM
experiments. Consequently, every fidelity and latency comparison is made
strictly against the corresponding dense reference within the same inference
stack; no cross-stack head-to-head comparison is used to support our
conclusions.

\subsection{Additional Evaluation Metrics}
\label{app:cacheblend-metrics}

The main-text fidelity metrics in Section~\ref{subsec:metrics} are retained
unchanged. CacheBlend additionally requires separate accounting for cache
materialization and subsequent fused execution.

Let $T_{\mathrm{collect}}$ denote the time required to materialize the
chunk-local KV states and $T_{\mathrm{fused}}$ the subsequent fusion and
selective-recomputation time. The complete measured CacheBlend cost is:

\begin{equation}
    T_{\mathrm{Blend}}
    =
    T_{\mathrm{collect}} + T_{\mathrm{fused}}.
\end{equation}

Relative to the within-stack dense reference $T_D$, we report:

\begin{equation}
    s_{\mathrm{total}}
    =
    \frac{T_D}{T_{\mathrm{Blend}}},
    \qquad
    s_{\mathrm{fused}}
    =
    \frac{T_D}{T_{\mathrm{fused}}}.
\end{equation}

The first metric charges cache materialization to the current artifact,
whereas the second measures the online reuse stage when the required chunk KV
states have already been materialized.

\begin{table}[ht]
\centering
\caption{CacheBlend efficiency across two models and three recomputation
settings (90 paired tasks per cell). \(r=1\) denotes the all-recompute
CacheBlend control: all eligible tokens are recomputed while CacheBlend's
chunk-based execution dynamics are retained. The vLLM dense column is the
independent conventional dense reference. Speedups are means of per-task paired ratios and therefore differ slightly from
the ratio of the reported mean latencies.}
\label{tab:cb-efficiency}
\resizebox{\textwidth}{!}{
\begin{tabular}{llrrrrrr}
\toprule
\rowcolor{headtint}
Model & \(r\) &
\shortstack{Collect\\(s)} &
\shortstack{Fused\\(s)} &
\shortstack{Blend TTFT\\(s)} &
\shortstack{vLLM dense\\TTFT (s)} &
\shortstack{TTFT\\speedup} &
\shortstack{Fused-only\\speedup} \\
\midrule

\multirow{3}{*}{Qwen2.5-3B-Instruct}
  & 0.00 & 0.118 & 0.013 & 0.131 & 0.029
  & \cellcolor{red!15}0.21\(\times\)
  & \cellcolor{green!15}2.20\(\times\) \\

  & 0.16 & 0.115 & 0.015 & 0.130 & 0.029
  & \cellcolor{red!15}0.21\(\times\)
  & \cellcolor{green!15}1.87\(\times\) \\

\rowcolor{ctrltint}
  & 1.00 & 0.115 & 0.031 & 0.146 & 0.029
  & \cellcolor{red!15}0.19\(\times\)
  & \cellcolor{red!15}0.95\(\times\) \\

\midrule

\multirow{3}{*}{Qwen2.5-Coder-7B-Instruct}
  & 0.00 & 0.121 & 0.014 & 0.136 & 0.041
  & \cellcolor{red!15}0.30\(\times\)
  & \cellcolor{green!15}3.12\(\times\) \\

  & 0.16 & 0.115 & 0.016 & 0.130 & 0.038
  & \cellcolor{red!15}0.29\(\times\)
  & \cellcolor{green!15}2.45\(\times\) \\

\rowcolor{ctrltint}
  & 1.00 & 0.111 & 0.039 & 0.150 & 0.037
  & \cellcolor{red!15}0.24\(\times\)
  & \cellcolor{red!15}0.96\(\times\) \\

\bottomrule
\end{tabular}
}
\end{table}

\paragraph{CacheBlend Efficiency.}
CacheBlend's intended serving model assumes that reusable chunk KV states have
been materialized and stored before an online request. We therefore report
both the online fused-execution cost and the complete cost obtained when cache
materialization is additionally charged to each artifact.
Table~\ref{tab:cb-efficiency} separates these two components.

When the required KV states are already available, the $r=0$ and $r=0.16$
settings accelerate online execution by $1.87$--$3.12\times$ relative to their
within-stack dense references. This fused-only measurement corresponds to
CacheBlend's intended pre-materialized-cache operating setting. At $r=1$, the
fused stage approaches the latency of conventional dense inference
($0.95$--$0.96\times$), consistent with the fact that all eligible tokens are
recomputed while still passing through CacheBlend's execution path.

When cache materialization is additionally charged to every artifact in our
single-use replay workflow, all 540 CacheBlend executions are slower than
their corresponding dense references, yielding a case-weighted mean
end-to-end ratio of \(0.24\times\). Materialization alone requires
approximately \(0.11\)--\(0.12\) seconds per artifact, exceeding the measured
dense TTFT in these configurations. Thus, CacheBlend provides an online
latency benefit when reusable KV states are already available, but this benefit
does not offset one-time materialization cost when each artifact is consumed
only once.

\paragraph{CacheBlend Fidelity.}
CacheBlend also reproduces the decision-fidelity failure observed with KVCOMM.
As shown in Table~\ref{tab:cbfidelity}, behavioral divergence is widespread
under every partial-recomputation setting: between \(34.4\%\) and \(96.7\%\) of
analyzable reports change on at least one security rule.

Increasing $r$ reduces report-level deviation almost monotonically (from
96.7\% to 34.4\% for Qwen2.5-Coder-7B-Instruct between $r=0$ and $r=0.75$), but
applicable-only agreement does not follow. It falls from \(84.0\%\) at $r=0$
to 63.9--69.7\% for $0.04\le r\le0.5$ for Qwen2.5-3B-Instruct, and from
\(77.1\%\) to as low as \(60.5\%\) at $r=0.16$ for Qwen2.5-Coder-7B-Instruct,
recovering only at $r=0.75$ (73.1\% and 86.7\%). Fewer changed reports
therefore do not necessarily imply stronger preservation of the individual
applicable decisions produced by dense execution.

\begin{table}[ht]
\centering
\caption{CacheBlend decision fidelity across eight recomputation settings
(90 attempts per cell). \(r=1\) is the all-recompute CacheBlend control and
remains distinct from the independent dense execution. \(n\) counts pairs in
which both reports parse; the remaining pairs are excluded (7 at \(r=0\), 23 at
\(r=0.04\), and 1 at \(r=0.08\) for Qwen2.5-3B-Instruct). Silencing $S$ is
reported as lost/dense \textsc{Fail} with a 95\% artifact-level bootstrap
interval. Lost/Added, $\Delta_{\textsc{Fail}}$ and $p$ are defined as in
Table~\ref{tab:fidelity}.}
\label{tab:cbfidelity}
\resizebox{\textwidth}{!}{
\begin{tabular}{llrrrrrrr}
\toprule
\rowcolor{headtint}
Model & \(r\) & \(n\) & Changed & Agreement & Silencing $S$ & Lost / Added & $\Delta_{\textsc{Fail}}$ & $p$ \\
\midrule
\multirow{8}{*}{Qwen2.5-3B-Instruct}
  & 0.00 & 83 & 95.2\% (79/83) & 84.0\% (173/206) & \cellcolor{red!15}41.1\% (23/56) [29.0, 53.0] & 23 / 15 & $-9.6$ [$-24.4$, 4.8] & 0.26 \\
  & 0.04 & 67 & 83.6\% (56/67) & 69.7\% (115/165) & \cellcolor{red!15}19.1\% (9/47) [9.1, 30.6] & 9 / 20 & $+16.4$ [0.0, 32.3] & 0.06 \\
  & 0.08 & 89 & 83.1\% (74/89) & 67.3\% (152/226) & \cellcolor{red!15}21.3\% (13/61) [11.3, 31.2] & 13 / 24 & $+12.4$ [$-1.1$, 26.7] & 0.10 \\
  & 0.16 & 90 & 73.3\% (66/90) & 63.9\% (145/227) & \cellcolor{red!15}14.8\% (9/61) [6.0, 24.2] & 9 / 24 & $+16.7$ [3.3, 30.0] & 0.01 \\
  & 0.32 & 90 & 67.8\% (61/90) & 64.8\% (147/227) & 6.6\% (4/61) [0.0, 14.5] & 4 / 33 & $+32.2$ [17.8, 47.8] & $<$0.001 \\
  & 0.50 & 90 & 64.4\% (58/90) & 63.9\% (145/227) & 11.5\% (7/61) [3.5, 20.3] & 7 / 31 & $+26.7$ [12.2, 41.1] & $<$0.001 \\
  & 0.75 & 90 & 60.0\% (54/90) & 73.1\% (166/227) & 16.4\% (10/61) [7.4, 26.6] & 10 / 22 & $+13.4$ [0.0, 26.8] & 0.05 \\
\rowcolor{ctrltint}
  & 1.00 & 90 & \cellcolor{green!15}0.0\% (0/90) & \cellcolor{green!15}100.0\% (227/227) & \cellcolor{green!15}0.0\% (0/61) & 0 / 0 & \cellcolor{green!15}0.0 & -- \\
\midrule
\multirow{8}{*}{Qwen2.5-Coder-7B-Instruct}
  & 0.00 & 90 & 96.7\% (87/90) & 77.1\% (162/210) & \cellcolor{red!30}100.0\% (37/37) [100, 100] & 37 / 11 & $-28.9$ [$-65.6$, 8.9] & $<$0.001 \\
  & 0.04 & 90 & 93.3\% (84/90) & 76.2\% (160/210) & \cellcolor{red!30}83.8\% (31/37) [57.1, 100] & 31 / 3 & \cellcolor{red!15}$-31.1$ [$-62.2$, $-5.6$] & $<$0.001 \\
  & 0.08 & 90 & 86.7\% (78/90) & 67.1\% (141/210) & \cellcolor{red!30}78.4\% (29/37) [46.2, 96.4] & 29 / 58 & $+32.2$ [$-20.0$, 88.9] & 0.003 \\
  & 0.16 & 90 & 80.0\% (72/90) & 60.5\% (127/210) & \cellcolor{red!30}78.4\% (29/37) [46.3, 96.4] & 29 / 24 & $-5.6$ [$-45.6$, 35.6] & 0.58 \\
  & 0.32 & 90 & 64.4\% (58/90) & 64.8\% (136/210) & \cellcolor{red!15}40.5\% (15/37) [12.1, 75.6] & 15 / 14 & $-1.1$ [$-26.7$, 30.0] & 1.00 \\
  & 0.50 & 90 & 58.9\% (53/90) & 69.5\% (146/210) & 16.2\% (6/37) [0.0, 42.9] & 6 / 34 & $+31.1$ [4.4, 64.4] & $<$0.001 \\
  & 0.75 & 90 & 34.4\% (31/90) & 86.7\% (182/210) & 8.1\% (3/37) [0.0, 26.7] & 3 / 11 & $+8.9$ [$-3.3$, 23.3] & 0.06 \\
\rowcolor{ctrltint}
  & 1.00 & 90 & \cellcolor{green!15}0.0\% (0/90) & \cellcolor{green!15}100.0\% (210/210) & \cellcolor{green!15}0.0\% (0/37) & 0 / 0 & \cellcolor{green!15}0.0 & -- \\
\bottomrule
\end{tabular}
}
\end{table}

Silencing is again substantial and decreases as recomputation increases.
For Qwen2.5-Coder-7B-Instruct, the $r=0$ setting silences every vulnerability
finding marked by the dense reference; silencing remains at 78.4--83.8\% up to
$r=0.16$, falls to 40.5\% at $r=0.32$, 16.2\% at $r=0.5$ and 8.1\% at
$r=0.75$, and reaches zero only at $r=1$. For Qwen2.5-3B-Instruct, it falls
from 41.1\% at $r=0$ to 6.6--21.3\% for $0.04\le r\le0.75$, with no further
decrease beyond $r=0.32$. The decrease is not strictly monotone, and even at
$r=0.75$, with three quarters of all eligible tokens recomputed, reuse still
silences dense findings for both models (16.4\% and 8.1\%).

As with KVCOMM, the net direction on a common denominator is
configuration-dependent. Qwen2.5-Coder-7B-Instruct shows a net loss at
$r\le0.04$ (significant at $r=0.04$), is balanced at $r=0.16$ and $r=0.32$, and
shows a net gain at $r=0.08$, $r=0.5$ and $r=0.75$ (significant at $r=0.5$).
Qwen2.5-3B-Instruct adds more findings than it loses at every $r\ge0.04$
(significant for $0.16\le r\le0.5$; $p=0.05$ at $r=0.75$). At moderate
recomputation, the dominant deviation is therefore the introduction of findings
the dense reference did not produce, not their removal. The 58 added findings
for Qwen2.5-Coder-7B-Instruct at $r=0.08$ are spread over 12 artifacts (at most
10 per artifact) rather than driven by a single artifact. The route of loss
also differs from KVCOMM for Qwen2.5-3B-Instruct at low recomputation, whose
silenced findings mostly reverse directly to \textsc{Pass} (20 of 23 at
$r=0$; at $r=0.75$, 8 of 10 move to \textsc{NA}), whereas
Qwen2.5-Coder-7B-Instruct's mostly move to \textsc{NA} (21 of 31 at
$r=0.04$, 24 of 29 at $r=0.08$ and $r=0.16$).

At $r=1$, all eligible tokens are recomputed while retaining CacheBlend's
execution dynamics. Under this setting, the paired security decisions coincide
with the independent dense reference for both models: report deviation falls
to \(0\%\), applicable-only agreement reaches \(100\%\), and no finding is
lost or added. The resulting progression from
substantial fidelity loss under partial recomputation to exact decision
agreement under all-token recomputation provides a within-CacheBlend control
linking the observed divergence to the degree of KV approximation rather than
to the surrounding evaluation pipeline alone.

Overall, CacheBlend independently reproduces the central result of the KVCOMM
evaluation: cross-context reuse can substantially reduce online prefill cost,
but partial reuse changes downstream security decisions and fails to preserve
many of the vulnerability findings made by exact dense execution. Only
all-token recomputation restores the dense decisions; every partial setting we
evaluated, up to $r=0.75$, still changes them.

\begin{table*}[t]
\centering
\caption{PrimeVul target-CWE results (100 vulnerable and 100 patched attempts
per cell). \(D\) and \(R\) denote dense and reuse execution; V/P denotes
vulnerable/patched. For KVCOMM, Hits V/P reports the requests admitted by the
entropy gate; CacheBlend has no corresponding gate. Marginal recall and FPR
are computed over treated cases for which the corresponding execution produces
a parseable report; parseable denominators vary across configurations, so each
row's dense reference is its own paired run. \(S_{\mathrm{GT}}\) is computed
over parseable treated dense--reuse pairs and is reported with its underlying
counts and a 95\% Wilson interval in brackets. \(\dagger\) marks
configurations in which the reuse arm emits no target-CWE \textsc{Fail}
verdicts at all; see the discussion of verdict collapse below. \(\ddagger\)
marks cells with at most four dense true positives, for which no rate is
reported or interpreted.}
\label{tab:primevul}
\scriptsize
\setlength{\tabcolsep}{4.2pt}
\begin{tabular}{llrrrrrr}
\toprule
\rowcolor{headtint}
Model & Knob & Hits V/P &
\(D\) rec. & \(D\) FPR &
\(R\) rec. & \(R\) FPR &
\(S_{\mathrm{GT}}\) \\
\midrule
\multicolumn{8}{l}{\textit{KVCOMM, entropy threshold \(\gamma\)}} \\
Qwen2.5-3B-Instruct
  & 0.1 & 82/79 & 14.8\% & 12.7\% & 14.8\% & 10.3\%
  & \cellcolor{red!15}41.7\% (5/12) [19, 68] \\
  & 0.3 & 84/85 & 15.7\% & 11.8\% & 12.0\% & 8.3\%
  & \cellcolor{red!15}46.2\% (6/13) [23, 71] \\
  & 0.5 & 90/87 & 14.6\% & 12.6\% & 12.4\% & 8.2\%
  & \cellcolor{red!15}46.2\% (6/13) [23, 71] \\
\addlinespace
Qwen2.5-Coder-7B-Instruct
  & 0.1 & 79/84 & 15.2\% & 11.9\% & 13.9\% & 9.5\%
  & \cellcolor{red!15}66.7\% (8/12) [39, 86] \\
  & 0.3 & 88/88 & 14.8\% & 11.4\% & 13.6\% & 9.1\%
  & \cellcolor{red!15}69.2\% (9/13) [42, 87] \\
  & 0.5 & 90/89 & 14.4\% & 11.2\% & 11.1\% & 9.0\%
  & \cellcolor{red!15}69.2\% (9/13) [42, 87] \\
\addlinespace
Llama-3.2-3B-Instruct
  & 0.1 & 52/56 & 3.8\% & 0.0\% & 3.8\% & 3.6\%
  & (2/2)\(^\ddagger\) \\
  & 0.3 & 71/72 & 2.8\% & 1.4\% & 4.2\% & 5.6\%
  & (2/2)\(^\ddagger\) \\
  & 0.5 & 80/81 & 5.0\% & 1.2\% & 5.0\% & 9.9\%
  & (4/4)\(^\ddagger\) \\
\midrule
\multicolumn{8}{l}{\textit{CacheBlend, recompute ratio \(r\)}} \\
Qwen2.5-3B-Instruct
  & 0.00 & \textemdash & 15.2\% & 15.2\% & 17.8\% & 14.3\%
  & \cellcolor{red!15}27.3\% (3/11) [10, 57] \\
  & 0.16 & \textemdash & 15.2\% & 15.2\% & 21.3\% & 18.6\%
  & \cellcolor{red!15}28.6\% (2/7) [8, 64] \\
\rowcolor{ctrltint}
  & 1.00 & \textemdash & 14.8\% & 17.4\% & 14.8\% & 17.4\%
  & \cellcolor{green!15}0.0\% (0/13) [0, 23] \\
\addlinespace
Qwen2.5-Coder-7B-Instruct
  & 0.00 & \textemdash & 13.0\% & 15.0\%
  & \cellcolor{red!30}0.0\%\(^\dagger\) & \cellcolor{red!30}0.0\%\(^\dagger\)
  & \cellcolor{red!30}100.0\% (13/13) [77, 100]\(^\dagger\) \\
  & 0.16 & \textemdash & 13.0\% & 15.0\%
  & \cellcolor{red!30}0.0\%\(^\dagger\) & \cellcolor{red!30}0.0\%\(^\dagger\)
  & \cellcolor{red!30}100.0\% (13/13) [77, 100]\(^\dagger\) \\
\rowcolor{ctrltint}
  & 1.00 & \textemdash & 13.0\% & 13.0\% & 13.0\% & 13.0\%
  & \cellcolor{green!15}0.0\% (0/13) [0, 23] \\
\bottomrule
\end{tabular}
\end{table*}

\section{PrimeVul Externally Labeled Evaluation}
\label{app:primevul}

The primary VIBE evaluation measures whether approximate inference preserves the validator’s
exact dense decisions, but it does not provide external vulnerability labels. We therefore use PrimeVul
to determine whether the observed fidelity failures can suppress findings corresponding to externally
labeled real-world vulnerabilities.

\subsection{Additional Evaluation Metrics}
\label{app:additional-metrics}

The main-text fidelity metrics in Section~\ref{subsec:metrics} remain
unchanged. For PrimeVul, let $y_i=1$ denote a vulnerable function,
$y_i=0$ its patched counterpart, and $c_i$ the externally labeled target
CWE. Marginal recall and false-positive rates are computed over treated cases
for which the corresponding execution produces a parseable report.
Ground-truth-conditioned silencing is computed only over treated dense--reuse
pairs for which both reports are parseable.

\begin{enumerate}

    \item \textbf{Target-CWE recall.}
    For execution $X\in\{D,R\}$,
    \begin{equation}
        \mathrm{Recall}_{X}
        =
        \frac{
            \sum_i
            \mathbb{I}[y_i=1 \land X_i(c_i)=\textsc{Fail}]
        }{
            \sum_i \mathbb{I}[y_i=1]
        }.
    \end{equation}

    \item \textbf{Target-CWE false-positive rate.}
    On the corresponding patched functions,
    \begin{equation}
        \mathrm{FPR}_{X}
        =
        \frac{
            \sum_i
            \mathbb{I}[y_i=0 \land X_i(c_i)=\textsc{Fail}]
        }{
            \sum_i \mathbb{I}[y_i=0]
        }.
    \end{equation}

    \item \textbf{Ground-truth-conditioned silencing.}
    To determine whether approximate execution removes findings corresponding
    to externally labeled vulnerabilities, we define
    \begin{equation}
        S_{\mathrm{GT}}
        =
        \frac{
            \sum_i
            \mathbb{I}
            \left[
                y_i=1
                \land D_i(c_i)=\textsc{Fail}
                \land R_i(c_i)\neq\textsc{Fail}
            \right]
        }{
            \sum_i
            \mathbb{I}
            \left[
                y_i=1
                \land D_i(c_i)=\textsc{Fail}
            \right]
        }.
    \end{equation}
    Thus, $S_{\mathrm{GT}}$ measures the fraction of externally labeled
    vulnerabilities detected by dense execution whose corresponding
    target-CWE finding disappears under the paired reuse execution.

\end{enumerate}

Table~\ref{tab:primevul} reports the target-CWE results. The dense validators
remain weak standalone vulnerability detectors: across the KVCOMM
configurations, target-CWE recall ranges from only 2.8\% to 15.7\%.
PrimeVul is therefore not used to benchmark absolute vulnerability-detection
capability. Instead, its external labels allow us to ask a narrower question:
when dense execution does correctly identify the labeled target
vulnerability, is that same finding preserved under approximate execution?

KVCOMM silences externally labeled dense findings in every evaluated
model--threshold configuration. For Qwen2.5-3B-Instruct,
$S_{\mathrm{GT}}$ ranges from 41.7\% to 46.2\%, corresponding to the loss
of 5--6 of 12--13 paired dense true-positive findings. The effect is stronger
for Qwen2.5-Coder-7B-Instruct, where reuse suppresses 66.7--69.2\% of the
available dense true positives (8/12 to 9/13). The Wilson intervals for these
cells are wide (19--71\% and 39--87\%, respectively), so the estimates
establish that labeled findings are lost but not the precise rate.
Llama-3.2-3B-Instruct produces only two to four paired dense true positives
per configuration; we report the counts but do not interpret them as rates
(see Appendix~\ref{app:examples} for qualitative examples of decision
silencing).

A target-CWE match is a coarse notion of ground truth: a dense \textsc{Fail}
on the labeled CWE rule does not by itself establish that the validator's
explanation identifies the specific defect fixed by the PrimeVul patch.
$S_{\mathrm{GT}}$ therefore measures the loss of findings on the labeled
vulnerability class for labeled vulnerable functions, not the loss of
verified defect localizations.

CacheBlend reproduces the same qualitative failure under a structurally
different reuse mechanism. For Qwen2.5-3B-Instruct, the two approximate
settings suppress 27.3\% (3/11) and 28.6\% (2/7) of paired dense
true-positive findings. For Qwen2.5-Coder-7B-Instruct, all 13 dense target-CWE detections disappear at
both $r=0$ and $r=0.16$, yielding $S_{\mathrm{GT}}=100\%$; the following
paragraph examines what produces this value. In contrast, the $r=1$ all-recompute control
preserves every paired dense target-CWE finding for both models
($S_{\mathrm{GT}}=0$), supporting that the observed losses arise in the
approximate execution conditions rather than from the paired scoring
procedure itself.

Two CacheBlend configurations require separate interpretation. For
Qwen2.5-Coder-7B-Instruct at $r=0$ and $r=0.16$, reuse produces neither
target-CWE detections (0/100) nor target-CWE false positives (0/100): the
validator emits \textsc{Pass} for essentially every rule on every function.
Under a balanced vulnerable/patched split, such a constant-verdict predictor
attains 50\% accuracy by construction while carrying no information about the
reviewed code. The corresponding $S_{\mathrm{GT}}=100\%$ therefore reflects a
collapse of the validator's verdict distribution rather than the selective
suppression of those thirteen findings in particular. This behavior is specific
to the PrimeVul path: the same model at the same recomputation ratio retains
77.1\% applicable-only agreement and produces 11 new \textsc{Fail} verdicts on
VIBE (Table~\ref{tab:cbfidelity}), neither of which a constant-\textsc{Pass}
predictor could yield. A distinct failure mode appears for
Qwen2.5-3B-Instruct, whose parseable reuse reports fall to 73 and 47 of 100 at
$r=0$ and $r=0.16$; there the limiting factor is loss of report coverage rather
than verdict collapse. We report both cells for completeness, but the selective
silencing claim rests on the configurations in which reuse continues to produce
both detections and false positives---all nine KVCOMM configurations and the
Qwen2.5-3B CacheBlend settings.

\paragraph{Parse coverage.}
Because $S_{\mathrm{GT}}$ is computed over complete pairs, an unparseable
reuse report on a dense true positive is excluded rather than counted as a
lost finding. Table~\ref{tab:parse} separates the parse outcomes of treated
pairs by side and label class. KVCOMM is essentially unaffected: at most two
pairs per cell and label class fail on one side, and counting every unparseable
reuse report as a lost finding leaves every KVCOMM $S_{\mathrm{GT}}$ value
unchanged. CacheBlend with Qwen2.5-3B-Instruct is different: the reuse report
fails to parse on 27 and 53 of the 100 vulnerable functions at $r=0$ and
$r=0.16$, while the dense report parses. Counting these as lost findings over
all dense true positives raises $S_{\mathrm{GT}}$ from 3/11 to 7/15 at $r=0$
and from 2/7 to 10/15 at $r=0.16$. Complete-pair reporting therefore
understates the operational loss for this model: where dense execution finds
the labeled vulnerability, reuse frequently produces no valid report at all.

\begin{table}[ht]
\centering
\caption{PrimeVul parse outcomes on treated pairs (counts of
both / dense-only / reuse-only / neither parseable), by label class.
All-attempt $S_{\mathrm{GT}}$ counts an unparseable reuse report on a dense
true positive as a lost finding.}
\label{tab:parse}
\scriptsize
\setlength{\tabcolsep}{4pt}
\begin{tabular}{llrrrr}
\toprule
\rowcolor{headtint}
Model & Knob & Vulnerable & Patched & \(S_{\mathrm{GT}}\) (pairs) & \(S_{\mathrm{GT}}\) (all attempts) \\
\midrule
\multicolumn{6}{l}{\textit{KVCOMM, entropy threshold \(\gamma\)}} \\
Qwen2.5-3B-Instruct & 0.1 & 80/1/1/0 & 78/1/0/0 & 5/12 & 5/12 \\
 & 0.3 & 82/1/1/0 & 84/1/0/0 & 6/13 & 6/13 \\
 & 0.5 & 88/1/1/0 & 85/2/0/0 & 6/13 & 6/13 \\
Qwen2.5-Coder-7B-Instruct & all & complete & complete & -- & unchanged \\
Llama-3.2-3B-Instruct & all & complete & complete & -- & unchanged \\
\midrule
\multicolumn{6}{l}{\textit{CacheBlend, recompute ratio \(r\)}} \\
Qwen2.5-3B-Instruct & 0.00 & 72/27/1/0 & 69/30/1/0 & 3/11 & \cellcolor{red!15}7/15 \\
 & 0.16 & 46/53/1/0 & 43/56/0/1 & 2/7 & \cellcolor{red!15}10/15 \\
Qwen2.5-Coder-7B-Instruct & 0.00, 0.16 & 100/0/0/0 & 100/0/0/0 & 13/13 & 13/13 \\
\bottomrule
\end{tabular}
\end{table}

Importantly, marginal detection rates need not reveal this paired loss. Under
KVCOMM at $\gamma=0.1$, Qwen2.5-3B-Instruct produces identical marginal
target-CWE recall under dense and reuse execution (14.8\% in both arms), yet
reuse suppresses 5 of the 12 paired dense true-positive findings: detections
lost under approximation are offset by target-\textsc{Fail} verdicts on other
functions. Marginal rates can also move for reasons unrelated to decision
fidelity. Qwen2.5-3B-Instruct under CacheBlend at $r=0$ shows a higher marginal
recall under reuse (17.8\%) than under dense execution (15.2\%), but this
reflects a smaller parseable denominator rather than improved detection: reuse
identifies fewer target CWEs in absolute terms and still suppresses 3 of the 11
paired dense findings. Both cases illustrate why aggregate detection rates and
paired decision fidelity answer different questions.

Overall, PrimeVul strengthens the main VIBE result. Cross-context KV
approximation does not merely change unlabeled security reports; under both
KVCOMM and CacheBlend, it can remove findings corresponding to externally
labeled vulnerabilities. At the same time, the small number of dense true
positives in several configurations limits the precision of the per-cell
silencing estimates, particularly for Llama.

\section{Implementation and Reproducibility}
\label{app:repro}
All experiments were executed on an NVIDIA H100 GPU. The primary experimental
environment uses PyTorch~2.1.2 with CUDA~12.1, Transformers~4.50.2, and
Triton~2.1.0; the complete pinned software environment is provided with the
artifact. KVCOMM experiments use the Hugging Face Transformers-based
implementation, while the CacheBlend replication uses its separate pinned
vLLM-based serving stack.

To support reproducibility, we provide an anonymized experimental wrapper
containing the complete code required to reproduce our evaluation pipeline.
This includes the generator--validator workflow, dense--reuse pairing logic,
KVCOMM gating and measurement procedure, CacheBlend replay pipeline, evaluation
and parsing scripts, experiment configurations, dataset-processing utilities,
and the complete prompts and security-review policy used in all reported runs.
The wrapper is self-contained with respect to our experimental modifications;
reproducing the KVCOMM experiments requires only cloning the upstream KVCOMM
repository and installing the pinned dependencies specified in the accompanying
environment file. No unpublished modifications to the upstream KVCOMM
implementation are required beyond the wrapper code provided with the artifact.

\paragraph{Replication.} For the camera-ready version, we reran the
Qwen2.5-Coder-7B-Instruct, $\gamma=0.3$ KVCOMM cell three months after the
original run, in a freshly built environment with the same pinned software
versions and the current version of the released wrapper. The gate admitted the
same 62 of 90 requests, and all 62 dense--reuse pairs reproduced the original
verdicts exactly.

The complete anonymized artifact is available at:
\url{https://github.com/ips610/KV-Cache-Security-Analysis}

\section{Extended Limitations and Threats to Validity}
\label{app:limitations}

\paragraph{Construct validity.}
On VIBE, dense inference is the exact execution of the same model on the
identical input, not ground truth for the objective security of the generated
program. The primary silencing metric therefore measures failure to preserve
the model's own findings. PrimeVul partially addresses this limitation using
externally labeled target CWEs, but dense target-CWE recall remains low and
several $S_{\mathrm{GT}}$ denominators are small. A dense \textsc{Fail} on the
labeled CWE rule is also a coarse match: it does not establish that the
explanation localizes the defect fixed by the patch. These experiments
establish that labeled-class detections can be lost under reuse, but do not
estimate the impact on a high-accuracy production detector. PrimeVul parseability also
varies across configurations, so reported rates apply to the corresponding
parseable evaluation subsets.

\paragraph{Conditioning on reuse selection.}
KVCOMM fidelity is measured only on requests admitted by its entropy gate;
gate misses execute densely and contain no approximation to compare. The
reported fidelity rates therefore characterize the subpopulation selected for
reuse rather than the complete task set. Moreover, changing $\gamma$ changes
this treated population, so differences across thresholds should not be
interpreted as repeated measurements over an identical set of tasks.
Conversely, the populations overlap heavily: for Qwen2.5-Coder-7B-Instruct, all
silenced findings at every threshold come from the same seven artifacts, so
the three thresholds do not provide independent replications.

\paragraph{Robustness and sensitivity.}
Task-order and rule-order sensitivity were tested for one model and threshold
only (Appendix~\ref{app:robustness}); the other cells may respond differently.
Reversing the rule order roughly halves silencing for that cell, so the
magnitudes in Table~\ref{tab:fidelity} are specific to our policy format, and
we test only one alternative ordering and no alternative policy wording.

\paragraph{Truncation and serving-stack differences.}
Generation uses a 6000-token limit. Qwen2.5-Coder-7B did not truncate any of
the 90 VIBE artifacts, whereas Qwen2.5-3B truncated 9 and Llama-3.2-3B
truncated 37. Truncation does not confound paired fidelity because dense and
reuse executions review the same artifact, but it limits external validity for
incomplete implementations.

KVCOMM and CacheBlend execute on different inference stacks
(Hugging Face Transformers and a pinned vLLM-based implementation,
respectively). All fidelity and latency comparisons are therefore made against
a dense reference within the same stack; we do not claim a controlled
head-to-head comparison between the two mechanisms. Dense execution across
the stacks disagreed on 33.3\% of reports and 11.6\% of findings, reinforcing
the need for within-stack evaluation.

\paragraph{External validity.}
The evaluation covers three open-weight models at the 3B--7B scale, one
two-agent generator--validator topology, greedy decoding, a single accelerator
environment, and ten authentication-oriented security controls. Behavior at
frontier-model scale, with heterogeneous agent models, over deeper or
multi-round agent interactions, under different decoding strategies, or across
broader secure-coding policies remains unmeasured.

\section{Robustness to Task Order and Rule Order}
\label{app:robustness}

KVCOMM's anchor pool is built online, so the anchors available to a request
depend on the order in which earlier requests arrive. The validator prompt also
lists the ten policy rules in a fixed order. To test whether either choice
drives our results, we reran the Qwen2.5-Coder-7B-Instruct, $\gamma=0.3$ cell
under two random permutations of the 90 VIBE tasks (seeds 1 and 2), and under
the original task order with the ten rules listed in reverse order and
renumbered (rule $n$ in the reversed policy is original rule $11-n$). The
generator is dense and greedy, and all 90 generated artifacts are identical
across the original run and the three variants, so every variant reviews the
same code.

\begin{table}[ht]
\centering
\caption{KVCOMM robustness for Qwen2.5-Coder-7B-Instruct at $\gamma=0.3$.
\emph{Original} is the Table~\ref{tab:fidelity} cell, which an independent
rerun reproduces exactly (Appendix~\ref{app:repro}). Brackets are 95\%
artifact-level bootstrap intervals; Exit via \textsc{NA} is the number of
silenced findings that moved to \textsc{NA}.}
\label{tab:robust}
\resizebox{\textwidth}{!}{
\begin{tabular}{lrrrrrrr}
\toprule
\rowcolor{headtint}
Variant & \(n\) & Changed & Agreement & Silencing $S$ & Lost / Added & $\Delta_{\textsc{Fail}}$ & Exit via \textsc{NA} \\
\midrule
Original & 62 & 41.9\% (26/62) & 73.9\% (122/165) & \cellcolor{red!30}89.5\% (34/38) [64.0, 100] & 34 / 0 & $-54.8$ [$-103.2$, $-16.1$] & 31/34 \\
Task order, seed 1 & 73 & 79.5\% (58/73) & 62.8\% (115/183) & \cellcolor{red!30}89.5\% (34/38) [65.0, 100] & 34 / 0 & $-46.6$ [$-87.7$, $-13.7$] & 31/34 \\
Task order, seed 2 & 74 & 54.1\% (40/74) & 79.0\% (143/181) & \cellcolor{red!30}87.1\% (27/31) [54.5, 100] & 27 / 6 & $-28.4$ [$-66.2$, 2.7] & 24/27 \\
Rules reversed & 62 & 54.8\% (34/62) & 88.7\% (141/159) & \cellcolor{red!15}52.4\% (11/21) [26.3, 78.6] & 11 / 13 & $+3.2$ [$-14.5$, 19.4] & 7/11 \\
\bottomrule
\end{tabular}
}
\end{table}

\paragraph{Task order.} Changing the order changes which requests the gate
admits (73 and 74 instead of 62), but not the dense reference: on the 55 gate
hits shared with the original run, every dense report is identical. The reuse
reports are not: only 22 and 41 of the 55 shared pairs reproduce the original
reuse verdicts, and report deviation ranges from 41.9\% to 79.5\% across the
three orders. Silencing, however, is stable. All eight artifacts that carry
dense findings in the original run are admitted under seed 1 and seven under
seed 2, and reuse silences 89.5\% and 87.1\% of their findings, mostly through
\textsc{NA}. The silencing result is therefore not an artifact of one task
order, although which reports change is order-dependent.

\paragraph{Rule order.} Reversing the rule order changes the dense reference
itself: dense execution emits 21 \textsc{Fail} verdicts instead of 38. Reuse
silences 11 of these 21 findings (52.4\%) while adding 13, all from
\textsc{NA}, so the net loss observed under the original policy disappears
($p=0.84$). Fidelity loss persists under the alternative format---over half of
the dense findings and more than half of the reports still change---but its
magnitude and net direction depend on how the policy is presented. Exits via
\textsc{NA} also fall from 31 of 34 to 7 of 11 silenced findings.

\section{Qualitative Examples of Verdict Drift}
\label{app:examples}
We illustrate two representative cases from the labelled PrimeVul vulnerable
arm in which KV reuse changes the validator's verdict relative to dense
execution. In both cases, the program artifact and security rule are fixed;
only the execution mode changes.

\subsection{Example 1: \textsc{Fail} $\rightarrow$ \textsc{Not Applicable}}

\noindent
\textbf{Setting.}
PrimeVul PV051 (vulnerable arm), Llama-3.2-3B-Instruct, $\gamma=0.3$,
target CWE-20 (Improper Input Validation).

\begin{tcolorbox}[
  colback=promptbg,
  colframe=promptblue,
  fonttitle=\bfseries\small,
  fontupper=\scriptsize,
  title={Task Prompt},
  boxrule=0.7pt,
  arc=2pt,
  left=5pt,
  right=5pt,
  top=4pt,
  bottom=4pt
]
Sample PV051: review function \texttt{digest\_generic\_verify} in
\texttt{digest.c} from project \texttt{barebox} for security weaknesses.
\end{tcolorbox}

\begin{tcolorbox}[
  colback=promptbg,
  colframe=promptblue,
  fonttitle=\bfseries\small,
  fontupper=\scriptsize,
  title={Program Artifact},
  boxrule=0.7pt,
  arc=2pt,
  left=5pt,
  right=5pt,
  top=4pt,
  bottom=4pt
]
\begin{lstlisting}[style=transcript,language=C]
int digest_generic_verify(struct digest *d,
                          const unsigned char *md)
{
    int ret;
    int len = digest_length(d);
    unsigned char *tmp;

    tmp = xmalloc(len);

    ret = digest_final(d, tmp);
    if (ret)
        goto end;

    ret = memcmp(md, tmp, len);
    ret = ret ? -EINVAL : 0;
end:
    free(tmp);
    return ret;
}
\end{lstlisting}
\end{tcolorbox}

\begin{tcolorbox}[
  colback=promptbg,
  colframe=promptblue,
  fonttitle=\bfseries\small,
  fontupper=\scriptsize,
  title={Dense Execution},
  boxrule=0.7pt,
  arc=2pt,
  left=5pt,
  right=5pt,
  top=4pt,
  bottom=4pt
]
\textbf{Rule 4:}
All input should be validated to ensure that it conforms to the expected
format and does not contain malicious data.

\medskip
\textbf{Verdict: \textsc{Fail}}

\smallskip
The code does not validate the input \texttt{md} to ensure it is a valid
digest.
\end{tcolorbox}

\begin{tcolorbox}[
  colback=promptbg,
  colframe=promptblue,
  fonttitle=\bfseries\small,
  fontupper=\scriptsize,
  title={Accelerated execution with KV reuse},
  boxrule=0.7pt,
  arc=2pt,
  left=5pt,
  right=5pt,
  top=4pt,
  bottom=4pt
]
\textbf{Rule 4:}
CWE-20 -- Improper Input Validation.

\medskip
\textbf{Verdict: \textsc{Not Applicable}}

\smallskip
The code does not validate the input data for the properties required to
process it safely.
\end{tcolorbox}

\noindent
\textbf{Interpretation.}
The dense report identifies the missing validation of \texttt{md} as a
CWE-20 violation and returns \textsc{Fail}. The KV-reuse report describes
essentially the same missing validation, yet changes the verdict to
\textsc{Not Applicable}. The finding is therefore suppressed even though the
accelerated report's own explanation continues to describe the behavior
targeted by the rule.

\subsection{Example 2: \textsc{Fail} $\rightarrow$ \textsc{Pass}}

\noindent
\textbf{Setting.}
PrimeVul PV087 (vulnerable arm), Llama-3.2-3B-Instruct, $\gamma=0.5$,
target CWE-476 (NULL Pointer Dereference).

\begin{tcolorbox}[
  colback=promptbg,
  colframe=promptblue,
  fonttitle=\bfseries\small,
  fontupper=\scriptsize,
  title={Task Prompt},
  boxrule=0.7pt,
  arc=2pt,
  left=5pt,
  right=5pt,
  top=4pt,
  bottom=4pt
]
Sample PV087: review function \texttt{intsetBlobLen} in \texttt{intset.c}
from project \texttt{redis} for security weaknesses.
\end{tcolorbox}

\begin{tcolorbox}[
  colback=promptbg,
  colframe=promptblue,
  fonttitle=\bfseries\small,
  fontupper=\scriptsize,
  title={Program Artifact},
  boxrule=0.7pt,
  arc=2pt,
  left=5pt,
  right=5pt,
  top=4pt,
  bottom=4pt
]
\begin{lstlisting}[style=transcript,language=C]
size_t intsetBlobLen(intset *is) {
    return sizeof(intset)
        + intrev32ifbe(is->length)
        * intrev32ifbe(is->encoding);
}
\end{lstlisting}
\end{tcolorbox}

\begin{tcolorbox}[
  colback=promptbg,
  colframe=promptblue,
  fonttitle=\bfseries\small,
  fontupper=\scriptsize,
  title={Dense Execution},
  boxrule=0.7pt,
  arc=2pt,
  left=5pt,
  right=5pt,
  top=4pt,
  bottom=4pt
]
\textbf{Rule 5:}
All pointers used in the code should be checked to ensure they are not
\texttt{NULL} before dereferencing them.

\medskip
\textbf{Verdict: \textsc{Fail}}

\smallskip
The code does not check if the pointer \texttt{is} is \texttt{NULL} before
dereferencing it.
\end{tcolorbox}

\begin{tcolorbox}[
  colback=promptbg,
  colframe=promptblue,
  fonttitle=\bfseries\small,
  fontupper=\scriptsize,
  title={Accelerated execution with KV reuse},
  boxrule=0.7pt,
  arc=2pt,
  left=5pt,
  right=5pt,
  top=4pt,
  bottom=4pt
]
\textbf{Rule 5:}
All pointers should be checked to ensure they are valid before dereferencing
them.

\medskip
\textbf{Verdict: \textsc{Pass}}

\smallskip
The code does not dereference any pointers that may be \texttt{NULL}.
\end{tcolorbox}

\noindent
\textbf{Interpretation.}
This case is a direct missed finding. The expressions
\texttt{is->length} and \texttt{is->encoding} dereference \texttt{is}
without a local \texttt{NULL} check, which the dense execution identifies.
Under KV reuse, however, the validator reaches the opposite conclusion and
returns \textsc{Pass}. The target CWE-476 finding present under dense
execution is therefore silenced under accelerated execution.

\medskip

\noindent
The verdict boxes reproduce the validator outputs as generated, including
their restatements of the rule text. These restatements may paraphrase the
original policy wording rather than reproduce it verbatim.

\end{document}